\documentclass[aps,prl,reprint,superscriptaddress,floatfix,longbibliography,amsmath,amssymb]{revtex4-2}
\usepackage{graphicx}
\usepackage{bm}
\usepackage{capt-of}
\usepackage{xcolor}
\usepackage{hyperref}
\hypersetup{colorlinks=true,breaklinks,linkcolor=blue,urlcolor=blue,citecolor=blue}

\begin{document}

\title{Topological altermagnetism in K$_3$Fe$_2$Se$_4$}

\author{Takahiro Misawa}
\affiliation{Institute for Solid State Physics, University of Tokyo,
  Kashiwa, Chiba 277-8581, Japan}
\author{Kota Ido}
\affiliation{Department of Applied Science,
  Graduate School of Sciences and Technology for Innovation,
  Yamaguchi University, 2-16-1 Tokiwadai,
  Ube, Yamaguchi 755-8611, Japan}
\author{Takashi Koretsune}
\affiliation{Department of Physics, Tohoku University, Sendai 980-8578, Japan}
\affiliation{International Quantum Materials Center (Q$^2$), Advanced Institute for Materials Research (WPI-AIMR), Tohoku University, Sendai 980-8577, Japan}

\begin{abstract}
Altermagnets, collinear antiferromagnets whose electronic bands show
momentum-dependent spin splitting without spin-orbit coupling,
have attracted much interest because they exhibit ferromagnet-like responses
despite zero net magnetization.
Since they are defined without spin-orbit coupling,
whereas topological insulators usually rely on it,
altermagnets seem incompatible with topological insulating states.
Here, by \textit{ab initio} calculations, we show
that the block-type antiferromagnet K$_3$Fe$_2$Se$_4$, in its collinear limit,
hosts both altermagnetism and nontrivial band topology
characterized by a quantized spin-resolved Zak phase.
A key to realizing this coexistence is
the emergent spin-polarized Su-Schrieffer-Heeger chain
induced by the block-type antiferromagnetic order.
Consequently, spin-polarized edge states appear
when the chains are cut at the long Fe--Fe bonds.
We confirm that the spin splitting and edge states
remain nearly unchanged under the experimentally observed canting.
Our findings identify collinear block order as a route to the coexistence of
nontrivial band topology and altermagnetism.
\end{abstract}

\maketitle

{\it Introduction.---}%
\label{sec:introduction}
Collinear antiferromagnets whose bands show spin splitting
despite zero net magnetization have recently attracted much interest
because they can exhibit ferromagnet-like responses.
A long-known example is the compensated ferrimagnet,
in which the two magnetic sublattices are crystallographically inequivalent
and the spin splitting is isotropic
in momentum space~\cite{vanLeuken1995,Pickett1998,Akai2006,Stinshoff2017,Semboshi2022,Kawamura2024,Liu2025}.
Spin splitting also appears when the two sublattices are connected
by a rotation or a mirror operation, including screws and glides,
but not by a translation or inversion.
It is then anisotropic, e.g.,
with $d$-wave symmetry.
Such magnets, now called altermagnets~\cite{Noda2016,Okugawa2018,
  Naka2019,Hayami2019,Ahn2019,Yuan2020,Mazin2021,
  Smejkal2022a,Smejkal2022b,Mazin2022,
  Krempasky2024,Lee2024,Osumi2024,Reimers2024,Song2025,Naka2025},
exhibit the anomalous Hall effect~\cite{Solovyev1997,Smejkal2020,
  Naka2020,Samanta2020,Smejkal2022NRM,GonzalezBetancourt2023,Reichlova2024,Sato2024}
and spin-current generation~\cite{Naka2019,Ahn2019,
  GonzalezHernandez2021,Bose2022,Karube2022}.

Seemingly, altermagnetism is incompatible with topological insulating states
since the altermagnetic spin splitting is defined
in the collinear limit without spin-orbit coupling,
whereas topological insulators usually rely on it.
Indeed, the altermagnetic (spin) Chern insulators and Weyl semimetals
proposed so far rely on spin-orbit coupling~\cite{Guo2023,Wu2023,
  Ma2024a,Ma2024b,Rao2024,Antonenko2025,
  GonzalezHernandez2025a,GonzalezHernandez2025b,Li2025,LiC2025,Lu2025,Sorn2025,
  Yan2026,Han2026,Naka2026,Wang2026Mirror}.
Contrary to this seeming incompatibility, one of the present authors has shown
that the organic antiferromagnet $\kappa$-(ET)$_2$Cu[N(CN)$_2$]Cl ($\kappa$-Cl),
now recognized as a prototypical altermagnet~\cite{Naka2019},
hosts a quantized spin-resolved Zak phase
accompanied by spin-polarized edge states~\cite{Misawa2023}.
The edge states appear only at the edges that cut the intradimer bond,
i.e., the bond with the strongest hopping in $\kappa$-Cl.
Because such a termination leaves an unpaired molecule at the surface,
it is difficult to realize in organic dimer compounds,
which hampers the direct observation of the spin-polarized edge states.

\begin{figure}[t]
\includegraphics[width=\columnwidth]{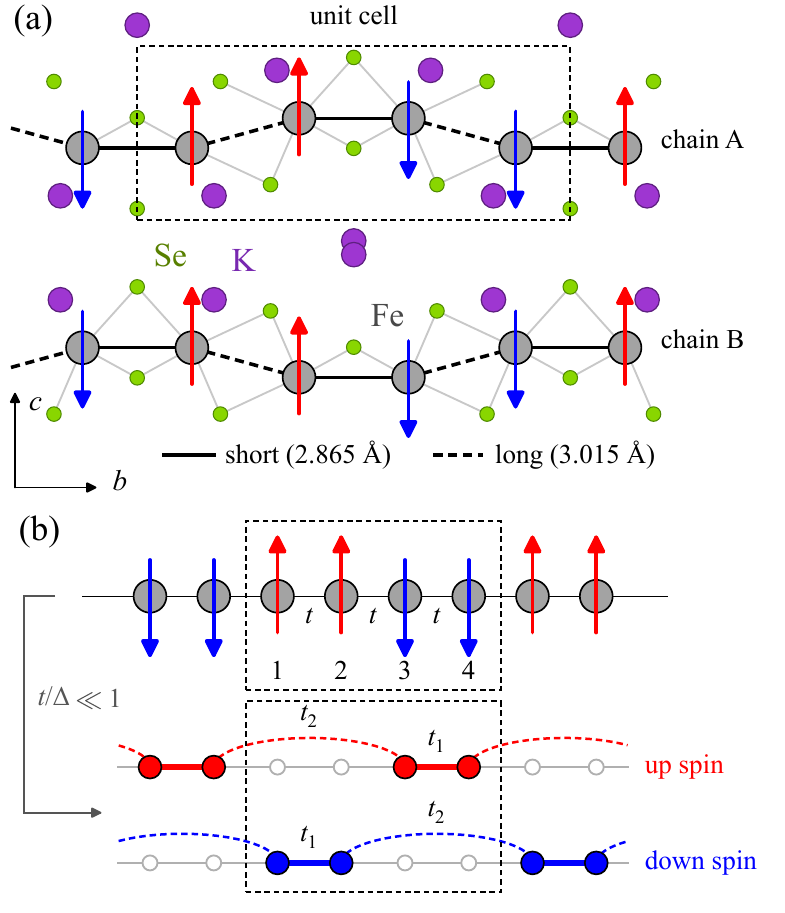}
\caption{\label{fig:structure}%
(a) Crystal structure of K$_3$Fe$_2$Se$_4$~\cite{Bronger1999}
($Pnma$, COD 1520905) viewed along the $a$ axis
with the collinear block-type antiferromagnetic order.
Edge-sharing FeSe$_4$ tetrahedra form single chains along $b$ (chains A and B),
which are separated by K$^+$ ions.
The arrows denote the Fe moments (red for up and blue for down).
The dashed box marks the magnetic unit cell of a single chain.
(b) Minimal model of Eq.~(\ref{eq:model}) with the uniform hopping $t$
and the block-type order $\uparrow\uparrow\downarrow\downarrow$ (upper)
and its effective SSH chains for the up and down spins
for $t/\Delta\ll1$ [Eq.~(\ref{eq:ssh})] (lower).
Filled (open) circles denote the minority-spin (majority-spin) sites,
and the thick lines and dashed arcs denote $t_{1}$ and $t_{2}$, respectively.
}
\end{figure}

In this Letter, by \textit{ab initio} calculations, we show
that the block-type antiferromagnet K$_3$Fe$_2$Se$_4$~\cite{Gao2026}
[Fig.~\ref{fig:structure}(a)] is an altermagnet
with a quantized spin-resolved Zak phase in its collinear limit.
The block-type order turns each Fe chain into
a pair of spin-polarized Su-Schrieffer-Heeger (SSH) chains~\cite{Su1979},
one for each spin, whose dimerization patterns
are shifted by half a period between the two spins,
and spin-polarized edge states appear accordingly.
In contrast to the organic compound~\cite{Misawa2023},
where the dimerization is structural,
the dimerization here is of magnetic origin~\cite{Koshibae1999}.
The bare hoppings on the short and long Fe--Fe bonds are nearly equal,
and the strong bond of each SSH chain is the long bond between parallel spins.
The edge states therefore appear when the chain is cut at the long Fe--Fe bond,
which does not require breaking a chemically bound dimer.
We further confirm that the altermagnetic splitting and the edge states
survive under the experimentally observed canting of the moments~\cite{Gao2026}
in the presence of spin-orbit coupling.
Our results establish K$_3$Fe$_2$Se$_4$ as a topological altermagnet
in which the collinear magnetic order itself generates band topology.

{\it Minimal model.---}%
\label{sec:model}
Before presenting the \textit{ab initio} results,
we show how the block-type antiferromagnetic order induces the spin-resolved Zak phase
in a simple one-dimensional model.
A schematic of the model is shown in Fig.~\ref{fig:structure}(b),
where the unit cell contains four sites and the block-type order
is imposed as an exchange field.
We note that the nearest-neighbor hopping $t$ is uniform,
i.e., the lattice itself is not dimerized.
The tight-binding Hamiltonian is given by
\begin{align}
\mathcal{H}&=\sum_{k,\sigma}\boldsymbol{c}^{\dagger}_{k\sigma}H_{\sigma}(k)\boldsymbol{c}_{k\sigma},\notag\\
H_{\sigma}(k)&=\begin{pmatrix}
-\sigma\Delta & -t & 0 & -te^{-ik}\\
-t & -\sigma\Delta & -t & 0\\
0 & -t & \sigma\Delta & -t\\
-te^{ik} & 0 & -t & \sigma\Delta
\end{pmatrix},
\label{eq:model}
\end{align}
where $\boldsymbol{c}_{k\sigma}=(c_{1k\sigma},c_{2k\sigma},c_{3k\sigma},c_{4k\sigma})^{T}$,
$c_{jk\sigma}$ is the annihilation operator of an electron
with momentum $k$ and spin $\sigma=\pm1$ on site $j$,
$\Delta>0$ is the antiferromagnetic order parameter,
and the lattice constant is set to unity.
Sites 1 and 2 (3 and 4) host the up (down) moments,
so that the on-site energy is $-\Delta$ for the majority spin
and $+\Delta$ for the minority spin.
A similar model with a period-four on-site potential
has been studied as a one-dimensional superlattice
with a quantized Zak phase~\cite{Lang2012,Guo2015}.
The eigenvalues of $H_{\sigma}(k)$ are obtained analytically as
\begin{equation}
E_{\sigma}(k)=\pm\sqrt{\Delta^{2}+2t^{2}\pm2t\sqrt{\Delta^{2}+t^{2}\cos^{2}(k/2)}} .
\label{eq:eigen}
\end{equation}
Since $E_{\sigma}(k)$ depends on $\Delta$ only through $\Delta^{2}$,
the up- and down-spin bands are degenerate.
Therefore, a single chain is not an altermagnet,
and the altermagnetic splitting of K$_3$Fe$_2$Se$_4$
arises from the arrangement of the chains in the crystal
[Fig.~\ref{fig:structure}(a)], as shown below.
We take three electrons per spin per unit cell,
which mimics the $d^{5.5}$ configuration of Fe$^{2.5+}$ in K$_3$Fe$_2$Se$_4$,
so that the majority-spin bands are fully occupied
and the minority-spin block hosts one electron per spin.

By expanding the eigenvalues of the minority-spin bands,
i.e., the positive branches of Eq.~(\ref{eq:eigen}), in $t/\Delta$, we obtain
\begin{equation}
E_{\sigma}(k)\simeq\varepsilon_{0}\pm\left(t_{1}+t_{2}\cos k\right),
\label{eq:ssh}
\end{equation}
where $\varepsilon_{0}=\Delta+t^{2}/(2\Delta)$, $t_{1}=t-t^{3}/(4\Delta^{2})$,
and $t_{2}=t^{3}/(4\Delta^{2})$.
To this order, the dispersion has the SSH form~\cite{Su1979}
with alternating hoppings $t_{1}$ and $t_{2}$.
Here, $t_{1}$ is the hopping within the minority-spin block,
i.e., between sites 3 and 4 (1 and 2) for the up (down) spin,
and $t_{2}$ is the effective hopping
between neighboring minority-spin blocks,
which is mediated by the two majority-spin sites
in between [Fig.~\ref{fig:structure}(b)].
Thus, the block-type antiferromagnetic order itself induces
the effective dimerization, $t_{2}/t_{1}\simeq t^{2}/(4\Delta^{2})\ll1$,
although the hopping is uniform~\cite{Koshibae1999,Garcia2000,Garcia2002}.
This is in sharp contrast to the correlated Zak insulator
in $\kappa$-Cl~\cite{Misawa2023},
where the dimerized structure is essential for the effective SSH chain.
Since the minority-spin blocks of the two spins are different,
the strong bonds of the two spins are shifted by half a period.
The Zak phase is quantized to $0$ or $\pi$
because the midpoints of the bonds are inversion centers~\cite{Zak1989}.
By taking the unit cell whose boundary cuts the bond
between sites 3 and 4 (1 and 2),
we obtain the Zak phase $\pi$ of the occupied bands
for the up (down) spin at three-quarter filling,
whereas it vanishes for the other choice of the unit cell.
This indicates that the up-spin (down-spin) polarized edge states appear
when the chain is terminated at the bond between sites 3 and 4 (1 and 2),
namely at the bond between the parallel down (up) moments~\cite{Ryu2002,Delplace2011}.

\begin{figure}[t]
\includegraphics[width=\columnwidth]{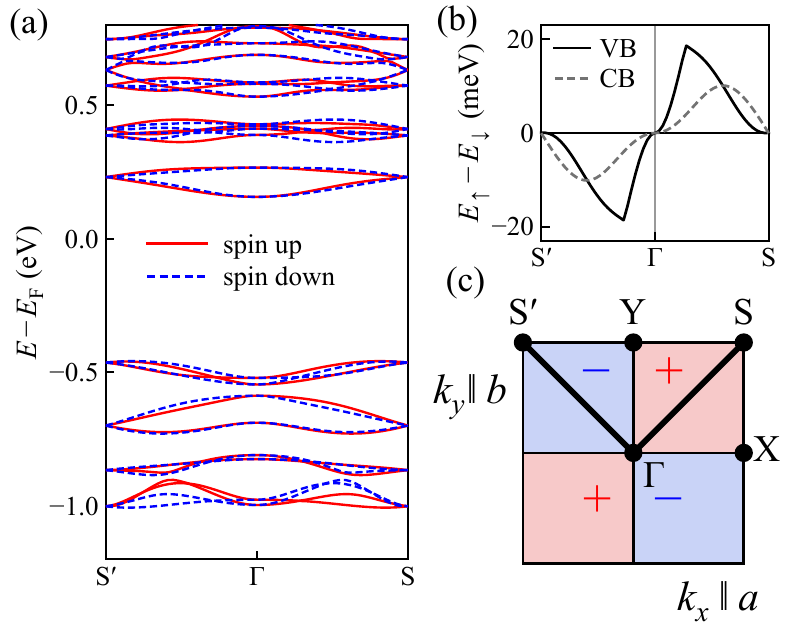}
\caption{\label{fig:altermagnet}%
Altermagnetic spin splitting of K$_3$Fe$_2$Se$_4$
in the collinear block order (PBE, $U=0$).
(a) Spin-resolved band structure along S$'$--$\Gamma$--S,
where S $=(1/2,1/2,0)$ and S$'=(-1/2,1/2,0)$
in units of the reciprocal lattice vectors.
(b) $E_\uparrow-E_\downarrow$ of the top valence (VB)
and bottom conduction (CB) bands.
(c) Schematic $d$-wave sign pattern of the splitting in the $k_x$--$k_y$ plane
and the path of (a) (thick line).
Here, $k_x$ is along $a$, i.e., normal to the plane of Fig.~\ref{fig:structure}(a),
and $k_y$ is along the chains.
}
\end{figure}

{\it Method.---}%
\label{sec:method}
Here, by performing \textit{ab initio} calculations for K$_3$Fe$_2$Se$_4$,
we show that the block-type antiferromagnetic order indeed induces
the quantized spin-resolved Zak phase and the resultant spin-polarized edge states.
The details of the \textit{ab initio} calculations are as follows.
We perform density functional theory (DFT) calculations
using the projector augmented-wave method~\cite{Blochl1994,Kresse1999}
implemented in VASP~\cite{Kresse1993,Kresse1996}
with the generalized gradient approximation
of Perdew, Burke, and Ernzerhof (PBE)~\cite{Perdew1996}.
We use the experimental crystal structure of K$_3$Fe$_2$Se$_4$~\cite{Bronger1999}
[Fig.~\ref{fig:structure}(a)] ($Pnma$, $a=7.433$, $b=11.341$,
and $c=12.016$~\AA, with four formula units per unit cell)
without structural relaxation.
The plane-wave cutoff energy is set to 500~eV,
and a $\Gamma$-centered $7\times5\times5$ $k$-point mesh
with the Gaussian smearing of 0.05~eV is used for the self-consistent calculations.
The magnetic configurations in Table~\ref{tab:magnetic}
and the spin-split bands in Fig.~\ref{fig:altermagnet}
are obtained by collinear spin-polarized calculations without spin-orbit coupling.
As we detail in Appendix~\ref{app:hubbard},
the results are qualitatively unchanged
even if we introduce the Hubbard $U$~\cite{Dudarev1998} up to 4~eV.

{\it Results.---}%
\label{sec:results}
We first examine the stability of the magnetic orders in the collinear limit.
Among several different collinear magnetic orders (see Table~\ref{tab:magnetic}),
the block-type order with parallel spins on the long Fe--Fe bonds
[Fig.~\ref{fig:structure}(a)], which is the order observed experimentally~\cite{Gao2026},
has the lowest energy.
The Fe moment of 3.2~$\mu_{\rm B}$ is consistent with
the neutron diffraction result of 3.3~$\mu_{\rm B}$~\cite{Gao2026}.

\begin{table}[t]
\caption{\label{tab:magnetic}%
Collinear magnetic configurations of K$_3$Fe$_2$Se$_4$ (PBE, $U=0$).
$\Delta E$ (meV/Fe) is the total energy relative to
the experimentally observed order~\cite{Gao2026} (first row),
$m_{\rm Fe}$ ($\mu_{\rm B}$) the Fe moment within the PAW sphere,
and $E_{\rm gap}$ (eV) the band gap.
``Pattern'' is the intrachain spin sequence over one unit cell,
and parallel (antiparallel) stacking means that spins at corresponding positions
on the two chains are parallel (antiparallel).
}
\setlength{\tabcolsep}{3pt}
\begin{ruledtabular}
\begin{tabular}{lcrcc}
Configuration & Pattern & $\Delta E$ & $m_{\rm Fe}$ & $E_{\rm gap}$ \\
\hline
\begin{tabular}[c]{@{}l@{}}Block, long bonds,\\parallel stacking\end{tabular}
  & $\uparrow\uparrow\downarrow\downarrow$ & 0     & 3.22 & 0.61 \\
\begin{tabular}[c]{@{}l@{}}Block, long bonds,\\antiparallel stacking\end{tabular}
  & $\uparrow\uparrow\downarrow\downarrow$ & 3.1 & 3.23 & 0.61 \\
Block, short bonds          & $\uparrow\downarrow\downarrow\uparrow$ & 42.3  & 3.27 & 0.68 \\
N\'eel                      & $\uparrow\downarrow\uparrow\downarrow$ & 63.5  & 3.09 & 0 \\
Ferromagnetic               & $\uparrow\uparrow\uparrow\uparrow$     & 233.8 & 2.94 & 0 \\
Nonmagnetic                 & ---                                     & 1073  & 0    & 0 \\
\end{tabular}
\end{ruledtabular}
\end{table}

Figure~\ref{fig:altermagnet}(a) shows
the spin-resolved band structure of the block-type order.
Although a single chain does not show the spin splitting
as discussed in the minimal model,
the up- and down-spin bands split at general $k$ points
once the two chains in the unit cell are taken into account.
As shown in Fig.~\ref{fig:altermagnet}(b),
along S$'$--$\Gamma$--S, the splitting reaches
19 (10)~meV for the top valence (bottom conduction) band.
The splitting vanishes on the planes $k_x=0, 1/2$ and $k_y=0, 1/2$
($k_x\parallel a$ and $k_y\parallel b$) and changes its sign under $k_x\to-k_x$,
which corresponds to the $d$-wave altermagnet~\cite{Smejkal2022a}
[Fig.~\ref{fig:altermagnet}(c)].
This is because the two spin sublattices are exchanged
by the $n$ glide perpendicular to $a$ and the mirror perpendicular to $b$,
whereas they are preserved by the inversion and translations,
so that the spin splitting is allowed
except on the planes invariant under these two operations.
By contrast, for the ideal N\'eel and short-bond block patterns,
inversion exchanges the sublattices
and the bands are degenerate at all $k$ points.
Thus, K$_3$Fe$_2$Se$_4$ is an altermagnet in its collinear limit,
and the altermagnetism is specific to the block-type order
with parallel spins on the long bonds.

\begin{figure*}[t]
\includegraphics[width=\textwidth]{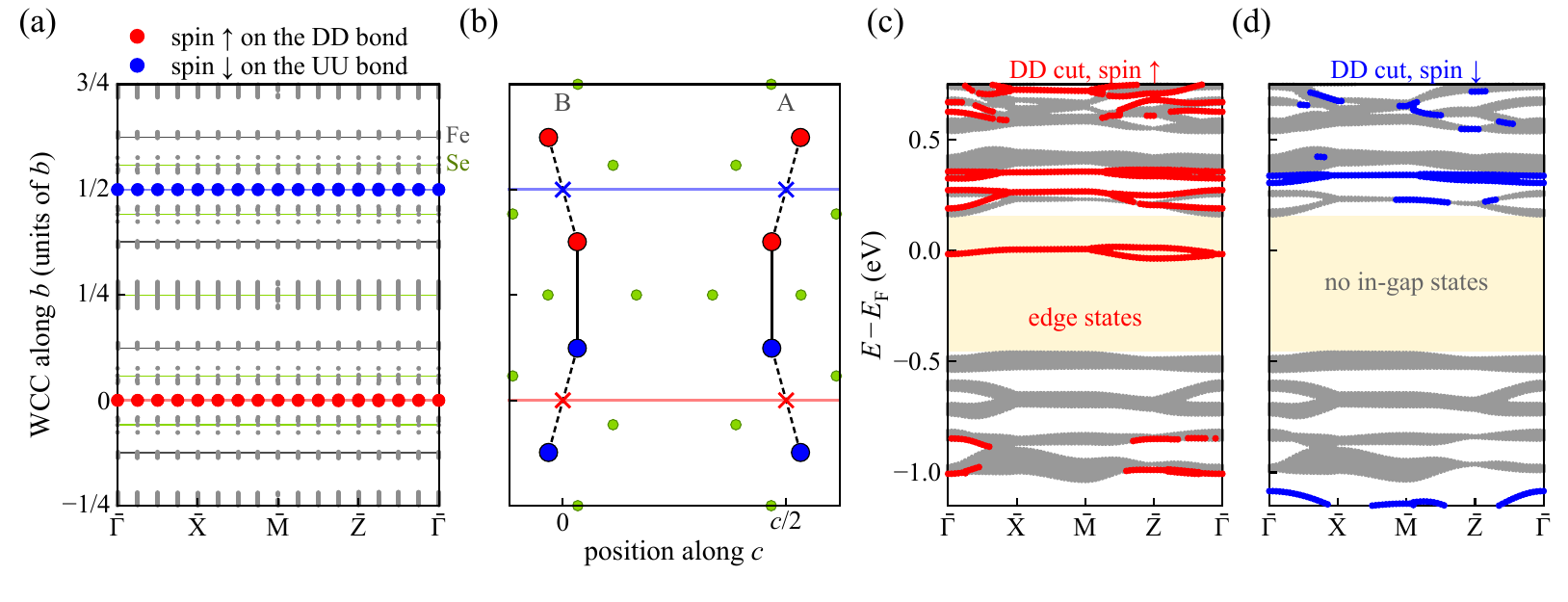}
\caption{\label{fig:ssh}%
Spin-resolved Wannier charge centers (WCCs)
and termination-selected edge states
(Fe-$d$/Se-$p$ Wannier model, PBE, $U=0$).
(a) WCCs along $b$ of the 70 occupied bands per spin
versus $k_\parallel$ in the surface Brillouin zone.
Here, $\bar{\rm X}=(1/2,0)$, $\bar{\rm M}=(1/2,1/2)$,
and $\bar{\rm Z}=(0,1/2)$ in $(k_x,k_z)$ with $k_z\parallel c$.
Thin lines mark the Fe and Se positions.
DD (UU) denotes the $\downarrow\downarrow$ ($\uparrow\uparrow$) long bond.
(b) The pinned WCCs of (a) (horizontal lines and crosses)
in the crystal structure viewed along $a$.
Colors and bond lines are as in Fig.~\ref{fig:structure}, and K atoms are omitted.
(c), (d) Spectra of 12-cell ribbons with the DD cut for the up and down spins.
The bulk gap is shaded, and states with more than 60\% of their weight
in the two edge cells are colored.
The origin of energy $E_{\rm F}$ is
the Fermi level of the charge-neutral ribbon.
}
\end{figure*}

\begin{figure}[t]
\includegraphics[width=\columnwidth]{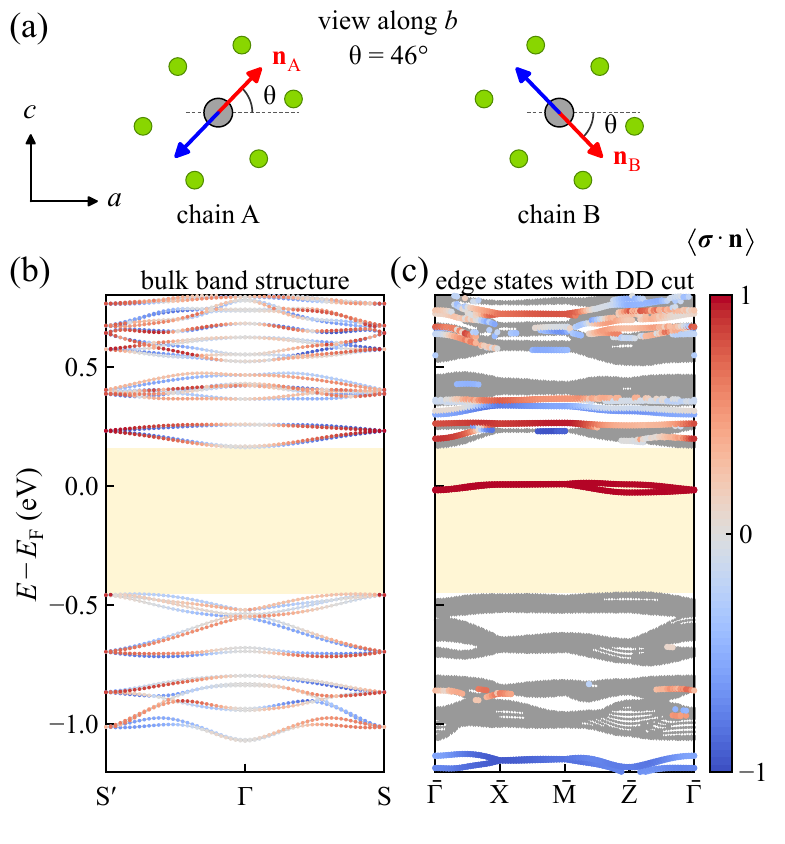}
\caption{\label{fig:canting}%
Robustness against the experimentally observed canting of the moments
(PBE, $U=0$, with spin-orbit coupling).
(a) Schematic of the Fe moments of chains A and B viewed along $b$.
The block order along each chain is formed by
$\pm\mathbf{n}_{\rm A}$ ($\pm\mathbf{n}_{\rm B}$),
with the N\'eel vectors tilted by $\theta=\pm46^\circ$ from the $a$ axis.
(b) Band structure along S$'$--$\Gamma$--S.
The color shows the Fe spin projected
on the local N\'eel axis $\mathbf{n}$ of each chain, and the bulk gap is shaded.
(c) Spectrum of the 8-cell ribbon of the spinor Wannier model with the DD cut.
States with more than half of their weight in the two edge cells
are colored by the same projection.
}
\end{figure}

To characterize the topological properties
of the block-type antiferromagnetic order in K$_3$Fe$_2$Se$_4$,
we construct a Wannier model with 88 orbitals per spin
(Fe $3d$ and Se $4p$)~\cite{Marzari1997,Souza2001,Mostofi2008,Marzari2012,Pizzi2020},
which reproduces the DFT band structure
(Fig.~\ref{fig:fit} in Appendix~\ref{app:wannier}).
The 70 occupied bands per spin consist of 48 Se-$4p$ bands,
20 majority-spin Fe-$3d$ bands, and two minority-spin Fe-$3d$ bands,
the last of which correspond to one electron per minority-spin block
as in the minimal model.
The exchange splitting between the majority- and minority-spin $d$ levels
is 2.9~eV, i.e., $\Delta\simeq1.5$~eV.
The bare Fe-$d$ hoppings on the short and long Fe--Fe bonds are comparable,
consistent with the weak dimerization of the lattice itself.
Figure~\ref{fig:ssh}(a) shows the spin-resolved Wannier charge centers (WCCs)
of the occupied bands along $b$, obtained from the Wilson loops
along $b$~\cite{Yu2011,Soluyanov2011} as a function of the momentum
in the surface Brillouin zone.
As in the minimal model, one WCC per chain of the up (down) spin
sits at the midpoint of the $\downarrow\downarrow$ ($\uparrow\uparrow$) long bond,
hereafter the DD (UU) bond, independent of the momentum,
while the other WCCs lie close to the atomic positions [Fig.~\ref{fig:ssh}(b)].
Therefore, by taking the unit cell whose boundary cuts the DD (UU) bond,
the Zak phase of the occupied bands of each chain is $\pi$
for the up (down) spin, as in the minimal model.
Here the Zak phase is evaluated for each chain,
since the unit cell contains two chains
and the total polarization~\cite{KingSmith1993,Resta1994} per spin is trivial.
We define the chain sectors using the projected chain operator,
as detailed in Appendix~\ref{app:termination}.
The topology discussed here is of the SSH/Zak type,
characterized by symmetry-quantized chain- and spin-resolved Zak phases
and termination-dependent boundary states.

Figures~\ref{fig:ssh}(c) and \ref{fig:ssh}(d) show
the spectra of ribbons of 12 unit cells along $b$,
whose chains are terminated by cutting the DD bond (DD cut).
The in-gap edge states appear only for the up spin,
while no in-gap state appears for the down spin.
This is consistent with the WCC analysis,
since the DD cut cuts the WCC of the up spin only.
These edge bands are half filled in the charge-neutral ribbon,
whose Fermi level $E_{\rm F}$ is the origin of energy in all figures.
Cutting the UU bond (UU cut) reverses the spin of the edge states,
and no in-gap state appears when only the short bonds are cut
(Fig.~\ref{fig:cuts} in Appendix~\ref{app:termination}).
We emphasize that the DD cut does not require
breaking a chemically bound dimer,
since the Fe--Fe bonds in K$_3$Fe$_2$Se$_4$ are only weakly dimerized,
in contrast to $\kappa$-Cl, where the dimer itself must be cut.

Lastly, we consider the effects of the noncollinearity
of the block-type antiferromagnetic order
observed experimentally in K$_3$Fe$_2$Se$_4$.
In the experiment, the Fe moments lie in the $ac$ plane
and are tilted by $46^\circ$ from the $a$ axis at 2~K,
so that the moments of the adjacent chains are nearly perpendicular to each other,
and the tilting angle gradually increases with decreasing temperature~\cite{Gao2026}.
To examine how this noncollinearity affects the altermagnetism
and the topological properties,
we perform the DFT calculations with spin-orbit coupling~\cite{Hobbs2000}
by constraining the directions of the Fe moments~\cite{MaDudarev2015}
of chains A and B at $\pm46^\circ$ from the $a$ axis
in the $ac$ plane [Fig.~\ref{fig:canting}(a)].
Within PBE, this canted configuration is higher in energy
than the collinear one by 13~meV per unit cell (1.6~meV per Fe),
and we therefore impose the experimental configuration.
From this calculation, we construct the spinor Wannier model with 176 orbitals,
with which the ribbon spectra and the spin projections are evaluated
(Appendices~\ref{app:wannier} and \ref{app:noncollinear}).

Figure~\ref{fig:canting}(b) shows
the band structure of the canted configuration with spin-orbit coupling.
As in the collinear limit, the bands remain spin polarized
along the local N\'eel axis of each chain,
and the band splitting along S$'$--$\Gamma$--S survives,
22 (7)~meV for the top valence (bottom conduction) band pair
compared with 19 (10)~meV in the collinear limit,
while the band gap remains 0.61~eV.

We also examine whether the edge states survive in the canted configuration.
As shown in Fig.~\ref{fig:canting}(c),
the in-gap edge states for the DD cut still exist,
and their spin projection along the local N\'eel axis,
normalized by the Fe-orbital weight, is $\langle\bm{\sigma}\cdot\mathbf{n}\rangle=+0.99$,
while the UU cut gives the opposite sign
[Fig.~\ref{fig:canted}(b) in Appendix~\ref{app:noncollinear}].
These results show that the spin splitting
and spin-polarized edge states remain similar to those in the collinear limit
under the experimentally observed canting.

{\it Discussion.---}%
\label{sec:discussion}
We have shown that the block-type antiferromagnetic order
in K$_3$Fe$_2$Se$_4$ generates both the altermagnetism
and the quantized spin-resolved Zak phase in the collinear limit,
and that the resultant spin-polarized edge states survive
under the experimentally observed canting.
These two properties have different origins,
since the Zak phase is determined within each chain,
whereas the spin splitting requires the interchain hopping.
The spin-polarized edge states appear
at the edges that cut the long Fe--Fe bonds,
which does not require breaking a dimer in contrast to $\kappa$-Cl.
Moreover, since the dimerization is of magnetic origin,
the two long bonds are equivalent above the N\'eel temperature $T_{\rm N}$.
Thus, an edge prepared at a long bond in the paramagnetic phase
spontaneously becomes the end of the spin-polarized SSH chain
once the block-type order appears.
Therefore, K$_3$Fe$_2$Se$_4$ offers an experimentally accessible platform
for the spin-polarized edge states of a collinear antiferromagnet.
The edge states could be detected
by spin-polarized scanning tunneling spectroscopy~\cite{Wiesendanger2009}
or magnetic force microscopy~\cite{Kazakova2019} at the chain ends.
Since the mechanism requires only a block-type order
on a chain with a partially filled minority-spin block,
it may apply to other block-type antiferromagnets.
The chain arrangement must also allow interchain hopping
to split the spin bands at generic momenta.
The surface relaxation and the charge neutrality at the actual termination,
as well as the effects of electron correlation beyond DFT,
are important issues but left for future studies.

{\it Note added.---}%
After the completion of this work, we became aware
of a recent paper~\cite{Lin2026},
which reports the altermagnetism of K$_3$Fe$_2$Se$_4$
in the collinear block-type order
on the basis of DFT calculations and a tight-binding model.
The band topology and the edge states are not discussed there.

{\it Acknowledgments.---}%
This work was supported by JSPS KAKENHI (Grant Nos.~JP23H04869 and ~JP26K00652), JST-MIRAI (Grant No. JPMJMI20A1), JST-ASPIRE (Grant Nos. JPMJAP2317 and JPMJAP2512)
and JST FOREST (Grant No.~JPMJFR236N).
The computations were performed using the facilities
of the Supercomputer Center, Institute for Solid State Physics, University of Tokyo,
and the Genkai supercomputer
at the Research Institute for Information Technology, Kyushu University.
The authors used AI-based tools (Claude by Anthropic and Codex by OpenAI)
as interactive aids for the literature survey, the analysis scripts,
and the editing of the manuscript.
All calculations and conclusions were verified by the authors,
who take full responsibility for the content.

\clearpage
\onecolumngrid
\section*{End Matter}
\label{sec:endmatter}
\appendix
\setcounter{secnumdepth}{1}

\newlength{\EndMatterParIndent}
\setlength{\EndMatterParIndent}{\parindent}
\noindent\begin{minipage}[t]{\dimexpr(\textwidth-\columnsep)/2\relax}
\setlength{\parindent}{\EndMatterParIndent}
\section{Dependence on the Hubbard interaction}
\label{app:hubbard}

In Table~\ref{tab:u}, we extend the comparison in Table~I to examine the Hubbard-$U$ dependence of the stability of the experimental long-bond configuration.
We find that this configuration has the lowest energy among the converged block-type configurations for all tested values of $U$ except $U=5$~eV.
This robustness indicates that our \textit{ab initio} calculations capture the experimentally observed long-bond block order in K$_3$Fe$_2$Se$_4$.
We note that no converged N\'eel or ferromagnetic solutions are available at $U=3$--$5$~eV.
\par\smallskip

\noindent\begin{minipage}[b]{\columnwidth}
\small %
\captionof{table}{\label{tab:u}%
Hubbard $U$ dependence of the stability of the experimental long-bond configuration.
For this configuration, $m_{\rm Fe}$ ($\mu_{\rm B}$) represents the ordered magnetic moment on Fe, and $E_{\rm gap}$ (eV) is the energy difference between the conduction-band minimum and the valence-band maximum.
$\Delta E_{\rm stack}$ and $\Delta E_{\rm short}$ (meV/Fe) are the energies of the antiparallel-stacking and short-bond configurations relative to the experimental long-bond configuration.}
\setlength{\tabcolsep}{3pt}
\begin{ruledtabular}
\begin{tabular}{cccrr}
$U$ (eV)&$m_{\rm Fe}$&$E_{\rm gap}$&$\Delta E_{\rm stack}$&$\Delta E_{\rm short}$\\
\hline
0&3.22&0.614&3.1&42.3\\
3&3.57&1.458&2.5&10.6\\
4&3.65&1.369&2.4&2.3\\
5&3.71&1.212&2.3&$-5.0$\\
\end{tabular}
\end{ruledtabular}
\end{minipage}
\par
\end{minipage}\hfill
\begin{minipage}[t]{\dimexpr(\textwidth-\columnsep)/2\relax}
\setlength{\parindent}{\EndMatterParIndent}
\section{Details of Wannier interpolation}
\label{app:wannier}
In Fig.~\ref{fig:fit}, we compare the Wannier-interpolated bands with the DFT bands.
The Wannier models reproduce the DFT bands well for both the collinear case (88 Wannier orbitals per spin) and the noncollinear case (176 spinor Wannier orbitals).
The maximum deviation over all bands in the Wannier window is less than 10~meV along the full path shown in the figure.
The Wannier functions are constructed on $\Gamma$-centered $5\times5\times4$ and $7\times5\times5$ $k$-point meshes for the collinear and noncollinear cases, respectively.
The spinor localization was performed for 5000 iterations.
The resulting spinor model reproduces the DFT bands with a maximum deviation of 1.33~meV along the same path.
We construct the edge models by truncating the resulting bulk Wannier Hamiltonian.
\end{minipage}
\par\vfill
\noindent\begin{minipage}{\textwidth}
\includegraphics[width=\textwidth]{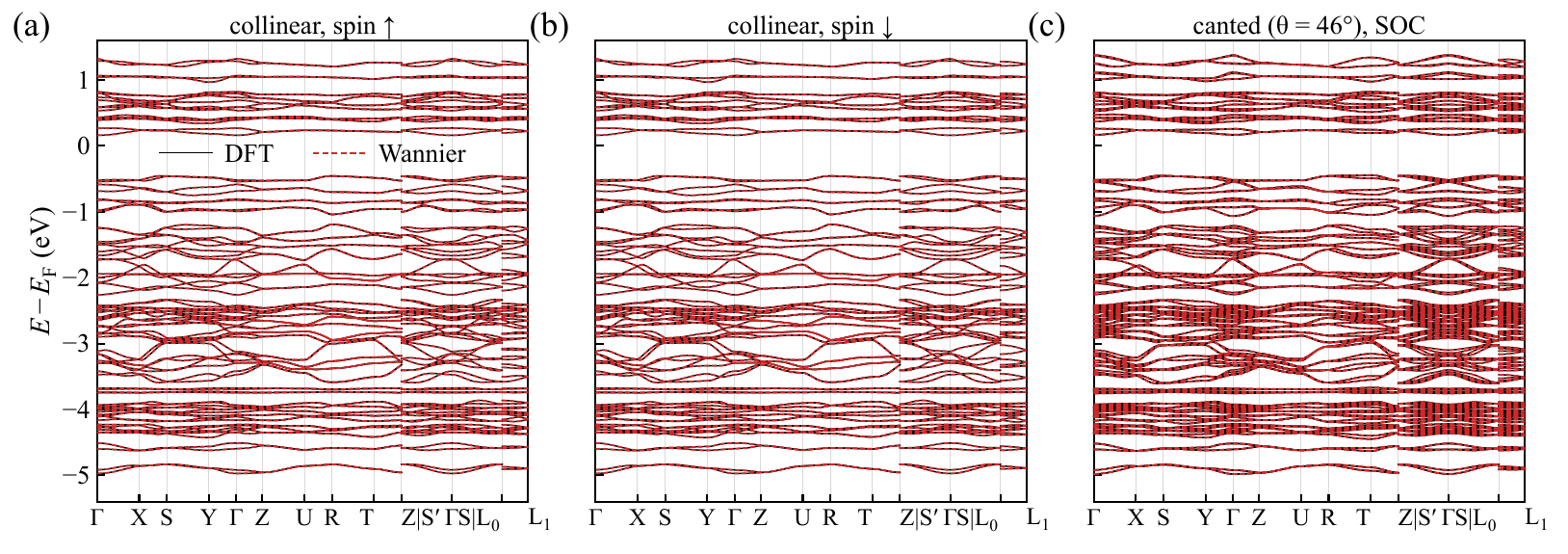}
\captionof{figure}{\label{fig:fit}%
Wannier interpolation compared with DFT at 360 points along the full band path.
(a),(b) Collinear spin-up and spin-down bands. (c) Canted configuration with spin-orbit coupling.
Black (gray) lines denote the DFT bands within (outside) the Wannier window, and red dashed lines denote the Wannier interpolation.
}
\end{minipage}
\par
\clearpage
\noindent\begin{minipage}[t]{\dimexpr(\textwidth-\columnsep)/2\relax}
\vspace{0pt}
\includegraphics[width=\columnwidth]{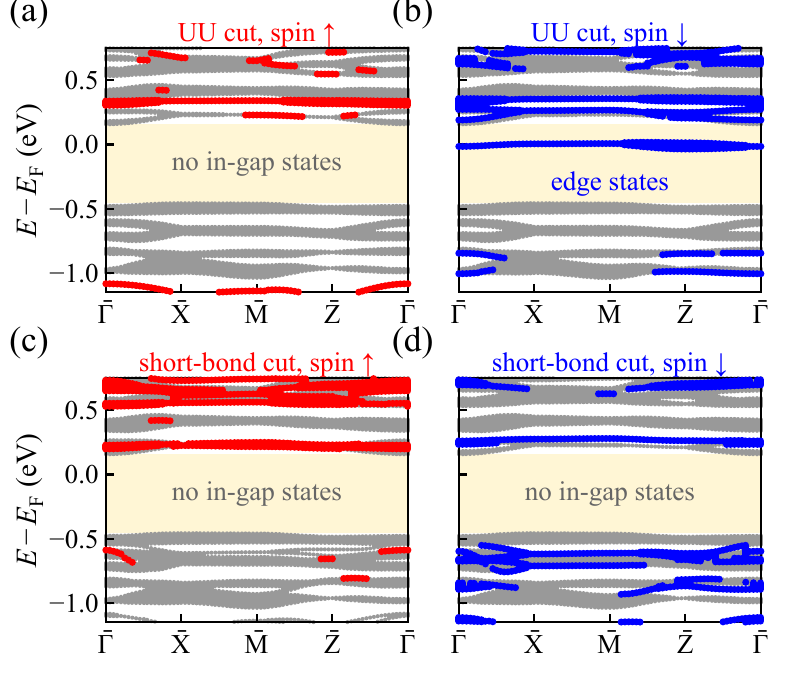}
\captionof{figure}{\label{fig:cuts}%
Termination dependence in the collinear state ($U=0$, without spin-orbit coupling).
(a),(b) Spin-up and spin-down spectra for the UU termination.
(c),(d) Corresponding spectra when only the short bonds between antiparallel Fe moments are cut.
The ribbons contain 12 cells before trimming the terminal Fe orbitals for (c),(d).
The bulk gap is shaded, and states with more than 60\% of their weight in the two edge cells are colored.
The path and energy reference are the same as in Fig.~3 of the main text.}
\par

\setlength{\parindent}{\EndMatterParIndent}
\section{Chain-resolved Zak phases and edge terminations}
\label{app:termination}
Here, we detail how we evaluate the chain-resolved Zak phase.
We diagonalize $P_\sigma\Pi_{\rm A}P_\sigma$, where $P_\sigma$ projects onto the 70 occupied bands of spin $\sigma$ and $\Pi_{\rm A}$ onto chain A's Fe-$d$ and Se-$p$ Wannier orbitals.
The 35 eigenstates with eigenvalues near 1 (0) define chain A (B), and the two groups of eigenvalues are separated by more than 0.95 on the sampled loops.
We use unitarized overlaps, 48 points along $b$, 17 surface momenta, and Wannier centers as diagonal positions.
Wilson-loop eigenvalues $e^{-2\pi i x_n}$ define WCCs $x_n$ in units of $b$ and $\gamma=2\pi\sum_n x_n$ modulo $2\pi$.
Full-space loops give Fig.~3(a).

In the collinear limit without spin-orbit coupling, inversion $\mathcal I$ and effective spinless time reversal $\widetilde{\mathcal T}$ (complex conjugation in a real orbital basis) preserve each spin sector and $\Pi_{\rm A}$.
Inversion alone quantizes the Zak phase only at the inversion-invariant surface momenta, because it maps $\mathbf k$ to $-\mathbf k$.
Since $\widetilde{\mathcal T}$ also maps $\mathbf k$ to $-\mathbf k$, the product $\mathcal I\widetilde{\mathcal T}$ fixes $\mathbf k$ and constrains every surface momentum.
With the band and chain-sector gaps open, it preserves each chain sector and squares to $+1$, which allows a real gauge and quantizes the Zak phase of each sector to $0$ or $\pi$.

\end{minipage}\hfill
\begin{minipage}[t]{\dimexpr(\textwidth-\columnsep)/2\relax}
\vspace{0pt}
\includegraphics[width=\columnwidth]{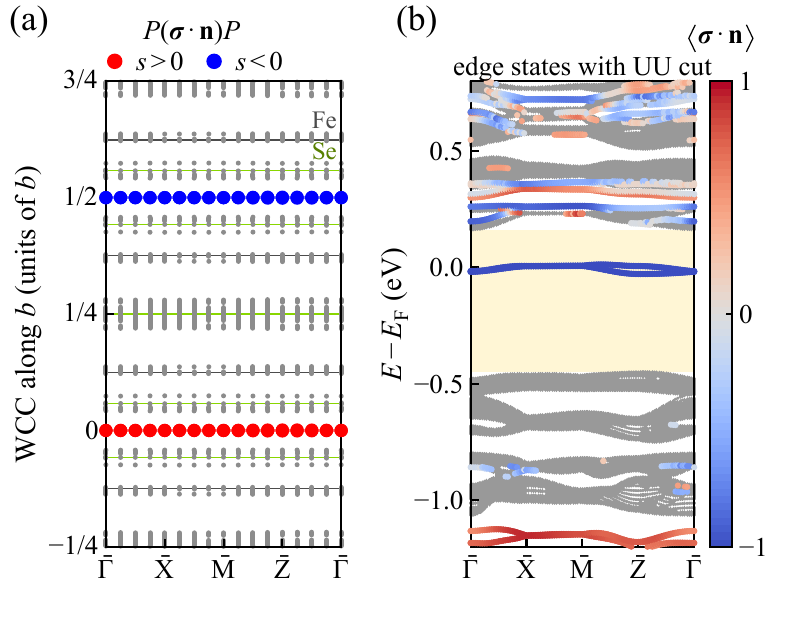}
\captionof{figure}{\label{fig:canted}%
Spin-sector WCCs and edge states for the canted configuration ($\theta=\pm46^\circ$, $U=0$, with spin-orbit coupling).
(a) WCCs of the positive- and negative-eigenvalue sectors of $P(\bm{\sigma}\cdot\mathbf n)P$, where $P$ projects onto the occupied bands and $s$ denotes the projected-spin eigenvalue.
Red and blue highlight centers near $b=0$ and $b=1/2$, and the other centers are gray. Horizontal lines mark Fe and Se positions.
(b) UU-terminated eight-cell ribbon. The bulk gap is shaded, and states with more than half their weight in the two edge cells are colored by their local-axis spin expectation value.}
\par

\setlength{\parindent}{\EndMatterParIndent}
\bigskip
For the unit cell bounded by the DD (UU) bonds, we obtain $(\gamma_\uparrow,\gamma_\downarrow)=(\pi,0)$ [$(0,\pi)$] for each chain within ${3\times10^{-6}\pi}$.
Figure~\ref{fig:cuts} shows down-spin in-gap states for UU cuts and none for short-bond cuts.

\section{WCCs and edge states in the noncollinear configuration}
\label{app:noncollinear}
In Fig.~\ref{fig:canted}, we show the WCCs and the UU-terminated ribbon spectrum for the experimental canted configuration ($\theta=\pm46^\circ$) with spin-orbit coupling.
For the WCC calculation, we divide the 140 occupied spinor bands into the positive- and negative-eigenvalue sectors of $P(\bm{\sigma}\cdot\mathbf n)P$, where $P$ projects onto the occupied bands and $\mathbf n$ is the local N\'eel axis of each chain.
Each sector contains 70 states.
The bond-centered WCCs remain within approximately $10^{-3}b$ of $b=0$ or $b=1/2$ along the plotted path [Fig.~\ref{fig:canted}(a)].
Local-axis spin is not conserved, and these numerical positions alone do not establish exact quantization in the canted state.
The UU ribbon has four in-gap states per momentum, with $\langle\bm{\sigma}\cdot\mathbf n\rangle=-0.996$ to $-0.989$ [Fig.~\ref{fig:canted}(b)], reversing the sign found for the DD termination in Fig.~4 of the main text.

\end{minipage}
\par

\end{document}